\documentclass[conference,letterpaper]{IEEEtran}
\IEEEoverridecommandlockouts
\usepackage{amsmath,amssymb,amsfonts}
\usepackage{algorithmic}
\usepackage{graphicx}
\usepackage{textcomp}
\usepackage{subcaption}
\usepackage[OT1]{fontenc}
\usepackage{pifont}
\usepackage{multirow}
\usepackage{threeparttable}
\usepackage{hyperref}
\usepackage{booktabs}

\usepackage[dvipsnames,svgnames]{xcolor, colortbl}

\usepackage[normalem]{ulem}
\newif\ifmarkup \markuptrue
\definecolor{LightCyan}{rgb}{0.88,1,1}
\def\BibTeX{{\rm B\kern-.05em{\sc i\kern-.025em b}\kern-.08em
    T\kern-.1667em\lower.7ex\hbox{E}\kern-.125emX}}
\begin{document}
\bstctlcite{IEEEexample:BSTcontrol}
\title{The Model Draws, the Tools Decide:\\
A Fully Open-Source, AI-Driven Extension of the 130\,nm IHP SG13G2 PDK\\
}
\author{
\IEEEauthorblockN{
Filippo Quadri,
Davide Schiavone,
David Mallas\'en,
David Atienza
}
\IEEEauthorblockA{
\textit{Embedded Systems Laboratory (ESL), EPFL}\\
Lausanne, Switzerland\\
filippo.quadri@epfl.ch}
}
\maketitle
\begin{abstract}
Large language model (LLM) agents now write code for many steps of the chip design flow, but anything that reaches silicon must be correct, whatever the model reports about its own work. We study this tension on a task that has so far required expert layout designers: drawing new standard cells.
We present AION (AI-Optimized Netlist-to-Layout), a fully open-source RTL-to-GDS flow in which an LLM agent extends the standard-cell library of the open IHP SG13G2 130\,nm PDK with cells derived from the target design. AION keeps deterministic every step that existing tools already solve well, from finding candidate cells in the synthesized netlist to place-and-route and signoff, and uses the model only where the search is open-ended: drawing the layout. Two choices make the agent usable. First, layout is posed as a coding task: the agent writes a Python generator on top of correct-by-construction primitives instead of raw GDS. Second, the agent is never trusted: it may edit a single file, only host-run DRC, LVS and routability checks decide whether a layout is accepted, and a cell is admitted to the library only if it beats the PDK cells it replaces, or if the designer chooses to keep it.
With Claude Opus~5.5, every cell drawn in our logged runs passed verification in the first loop turn, in a median of 5.7 minutes and 32k output tokens per cell (an estimated US\$1.31 per cell in API token costs), whereas the open-weight models we tried did not reach a single clean cell.
On a dual-precision posit ALU, hardened into a Tiny Tapeout tile sent for fabrication in September 2026, the extended library reduces standard-cell area by 8.37\% and routed wirelength by 11.50\% with respect to a PDK-only baseline in the same die, with clean signoff; on a RISC-V core and a SHA-256 core, it reduces standard-cell area by 4.64\% and 4.68\%, and routed wirelength by 5.25\% and 9.93\%. Finally, we distill the lessons learned into takeaways for applying LLM agents to physical design.
\end{abstract}


\section{Introduction}
\label{sec:Introduction}
Large language models (LLMs) are entering the chip design flow. They write hardware descriptions, SPICE netlists and C++ models from natural-language specifications~\cite{liu_verilogeval_2023, liu_rtlcoder_2024}, write testbenches, translates one hardware language to
another~\cite{davide_montebianco_2026}, assertions and verification tests, generate EDA scripts~\cite{liu_chipnemo_2024}, and act as agents that drive and tune EDA tools~\cite{he_chateda_2024}. This paper asks whether an LLM can also \emph{optimize} a design by drawing custom standard cells tailored to that design on the fly.

Coding agents are fast at building flows and scripts, and they often suggest solutions a designer had not considered. However, they produce a high volume of code and files, whose behavior the user does not fully understand and must either trust or spend a long time reviewing. In addition, LLM solutions are not always the most elegant or the best architected ones, so the quality of results still requires humans in the loop.
Finally, we cannot fully trust an agent's answer, as it sometimes hallucinates and reports that ``something is good'' when it is not. Therefore, its output must be checked with deterministic routines run outside the LLM context. In this work, we study this tension on a task that has so far required expert layout designers, i.e., the extension of standard-cell libraries with new cells.

\begin{figure*}
    \centering
    \includegraphics[width=\linewidth]{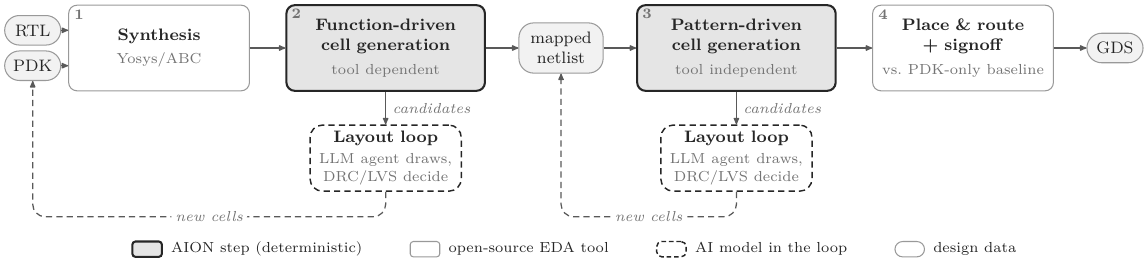}
    \caption{Simplified view of the AION flow. The design is first synthesized with
    PDK cells only. The function-driven step adds new or improved cells to the PDK,
    and the design is synthesized again against this extended library. The pattern-driven
    step then mines recurring cell clusters in the mapped netlist, replaces them with
    merged cells, and updates the netlist. Each new cell is drawn by an LLM agent inside
    a verification loop and then characterized. The final netlist, which uses both sets
    of extension cells, goes through place and route and signoff to produce the GDS.
    Gray boxes are deterministic AION steps and white boxes open-source EDA tools;
    the dashed layout loops are the only place where the flow calls an AI model 
    (an LLM may also help the designer write function-driven netlists outside the 
    flow, Sec.~\ref{subsec:functional_path}).}
    \label{fig:simplified_flow_overview}
\end{figure*}

Standard-cell libraries are designed once, ahead of time, for every design that will ever be mapped onto them. Such a library is a compromise: it serves the average design well, but it is tailored to none. Even a mature commercial library, with hundreds of cells and several drive strengths, offers the functions that most designs need and that the synthesis tool can map, not the ones that a specific design computes most often. This leads the synthesizer to decompose logic that a single complex gate could implement into chains of generic cells, at the expense of area, wirelength, delay, and power. Small libraries only make the gap more visible: the open-source IHP SG13G2 130\,nm PDK used in this work provides only 84 cells implementing 49 distinct functions~\cite{noauthor_ihp-gmbhihp-open-pdk_2026}. Performance- and power-critical designs have long complemented the foundry library with a few hand-crafted, design-specific cells, but each one must be drawn, made DRC- and LVS-clean, made routable and characterized at every corner, and this must be repeated for every design and every PDK, an effort that pays off only for high-volume or performance-critical chips.

\textbf{Why an LLM?} Most of what design-specific library extension requires is mechanical. Finding the parts of a design that would benefit from a new cell, such as recurring cell clusters, frequent Boolean functions, or the critical path, is a deterministic analysis of the netlist~\cite{liang_autocelllibx_2022, fu_temacle_2025, ren_celle_2026}. Cell generators can also automate layout~\cite{ziesemer_simultaneous_2014, kramer_lclayout_2026}, but a generator handles only the technologies, cell styles, and cases its code was written for. Supporting a new PDK, or a cell outside plain static CMOS such as a transmission-gate multiplexer, means extending the program, and a case the program does not foresee makes it fail rather than adapt. An LLM agent is not bound in this way: it reads the template and rules it is given, writes its own program and strategy, reasons about them, and repairs its own mistakes from tool feedback. It is maintained the way a new colleague is supervised, by improving its instructions rather than its code, provided that its verification is delegated to mechanical checks.

This paper presents AION (AI-Optimized Netlist-to-Layout), a fully open-source RTL-to-GDS flow that makes the standard-cell library a design-specific part of the implementation, with an LLM agent drawing every new cell. It keeps deterministic what existing tools already do well, and uses the model only for the open-ended search of cell layout, following a single principle: \textit{the model draws, the tools decide}.
AION's long-term goal is to extend PDKs to adapt to users' designs.
As shown in Fig.~\ref{fig:simplified_flow_overview}, AION starts from a first synthesis against the PDK library (step~1) and extends the library in two consecutive steps. A \emph{function-driven} step (step~2) ranks the Boolean functions the netlist computes, exposing functions that the library lacks or serves poorly, and re-synthesizes the design so that the mapper decides where to use the new cells. Thus, the cells added in this step depend on the synthesis mapper tool used, as the Boolean functions that are implemented as new standard cells must have a structure that the mapper can identify. A \emph{pattern-driven} step (step~3) mines the re-synthesized netlist for recurring clusters of cells and rewrites them with merged cells, formally proven equivalent using kepler-formal~\cite{noauthor_keplertechkepler-formal_2026}. Since it bypasses the mapper, this step can add cells that the mapper could never select, such as very complex cells with multiple inputs and outputs. In principle, if the synthesis tool could map any Boolean function with multiple inputs and outputs, the pattern-driven step could be merged into the function-driven one. The final netlist is placed, routed, and signed off (step~4), and compared with a PDK-only baseline.

Cells from both steps are drawn in the same layout loop, which rests on two design choices. First, \emph{layout as code}: the agent does not draw polygons, but writes a short Python program, leveraging the KLayout Python interface, that generates the cell from ready-made building blocks, which are correct by construction. Second, an \emph{untrusted agent}: nothing the agent says about its own work is believed, and a cell is accepted only if open-source DRC, LVS and routability checks pass. An accepted cell is characterized and frozen, so the whole flow can be re-run without a model.

We evaluate AION on a dual-precision posit ALU~\cite{mallasen_navigating_2025} in IHP SG13G2~\cite{noauthor_ihp-gmbhihp-open-pdk_2026}, implemented entirely within the IIC-OSIC-TOOLS container~\cite{pretl_github_2023} and hardened into a Tiny Tapeout~\cite{noauthor_tiny_nodate} tile submitted for fabrication in September 2026: against a PDK-only baseline in the same die, standard-cell area decreases by 8.37\% and routed wirelength by 11.50\%, with clean signoff. On a RISC-V core and a SHA-256 core, standard-cell area decreases by 4.64\% and 4.68\%, and routed wirelength by 5.25\% and 9.93\%, respectively.

Several building blocks of AION exist in isolation: library extension by mining post-mapping netlists~\cite{liang_autocelllibx_2022, fu_temacle_2025, ren_celle_2026}, NPN-based Boolean matching~\cite{huang_fast_2013}, formal equivalence checking, and LLMs in the cell-layout loop~\cite{ho_large_2024}. We combine them into a single flow that carries library extension from RTL to signed-off GDS in a manufacturable PDK, with an LLM agent as the layout designer. Specifically, we contribute:
\begin{itemize}
    \item a verification-gated agentic layout loop, in which an LLM agent draws each cell as code and only open-source tools decide on its outcome (Sec.~\ref{sec:agent});
    \item AION, a fully open-source flow that derives the new cells from the design itself and carries them, together with the PDK cells, from RTL to signed-off GDS (Secs.~\ref{sec:flow} and~\ref{sec:results});
    \item a study of the LLM agent itself, in which we report the time, tokens, and cost per cell, the quality of the layouts that the agent delivers and the failure modes of the open-weight models (Sec.~\ref{subsec:agent_results}), and distill from them four takeaways for applying LLM agents to physical design (Sec.~\ref{sec:lessons}).
\end{itemize}

Our results show that, with Claude Opus~5.5, every cell drawn in our logged runs passed verification in the first turn of the loop, in a few minutes, whereas the smaller open-weight models we tried did not reach a single clean cell.
\section{Related Work}
\label{sec:related_work}

\textbf{Design-specific library extension.}
AutoCellLibX~\cite{liang_autocelllibx_2022} showed that mining the post-mapping netlist for recurring sub-circuits and implementing them as new cells reduces design area; TeMACLE~\cite{fu_temacle_2025} made the extension aware of technology mapping, and CellE~\cite{ren_celle_2026} explores functionally equivalent implementations through equality saturation. These works established design-specific library extensions. They generate the layouts of the new cells with ASTRAN~\cite{ziesemer_simultaneous_2014}, a transistor-level cell generator, in the predictive FreePDK45 kit, and evaluate the gains mainly at the netlist level, with CellE also characterizing the new cells. AION builds on this line of work and extends the evaluation to the physical implementation: it carries the new cells through placement, routing, and signoff in a manufacturable PDK, where effects such as pin access, congestion around denser cells, and post-placement buffering also come into play.

\textbf{Cell layout generators.}
Transistor-level generators such as ASTRAN~\cite{ziesemer_simultaneous_2014} and LCLayout~\cite{kramer_lclayout_2026} derive cell layouts automatically from a netlist, but struggle with complex gates. They can in principle target other technologies, but they do not support manufacturer PDKs out of the box. Each new process needs a hand-written technology file that describes its layers and design rules, and a new cell style or a more complex cell often means extending the generator itself. AION is also tied to its technology, but that dependence is limited to a short PDK description and a small set of primitives in the layout API (layers, contacts, vias, and the cell template). Porting AION to a new PDK means rewriting these primitives. The agent's drawing strategies and the verification flow stay the same. The LLM agent draws each layout with these primitives, and a cell is accepted only after it passes deterministic, offline DRC, LVS, and routability checks. Whether a cell counts as verified never depends on the LLM's own judgment.

\textbf{LLMs and agents in EDA.}
LLMs have been used to generate and evaluate RTL~\cite{liu_verilogeval_2023, liu_rtlcoder_2024}, adapted to chip-design knowledge and EDA scripting~\cite{liu_chipnemo_2024}, and used as agents that orchestrate EDA tools~\cite{he_chateda_2024}. Closest to our work, Ho and Ren~\cite{ho_large_2024} place an LLM in the standard-cell layout loop: with ReAct prompting, the model generates device-clustering constraints that steer an existing layout generator toward smaller, routable sequential cells in a 2\,nm technology. There, the model guides a generator rather than writing the layout; the cells to improve are given as a benchmark, and the cells are not carried into a design. In AION, the agent writes the complete cell geometry, the cells are selected from the design itself, and every cell is carried through place-and-route and signoff.

\section{The AION Flow}
\label{sec:flow}

The goal of AION is to extend the standard-cell library of a PDK with cells tailored to optimize a target design, and to implement that design with the extended library. AION is a scripted pipeline that takes an RTL design to a signed-off GDS layout, using (as of today) only open-source tools from the IIC-OSIC-TOOLS container~\cite{pretl_github_2023}: cocotb~\cite{noauthor_cocotbcocotb_2026}, GHDL~\cite{noauthor_ghdlghdl_2026}, Verilator~\cite{snyder_verilator_2026}, Icarus Verilog~\cite{williams_steveicarusiverilog_2026} and Yosys/ABC~\cite{noauthor_yosyshqyosys_2026,noauthor_berkeley-abcabc_2026} for simulation and synthesis, kepler-formal~\cite{noauthor_keplertechkepler-formal_2026} for equivalence checking, ngspice~\cite{noauthor_ngspicengspice_2026} for circuit simulation, Magic~\cite{edwards_rtimothyedwardsmagic_2026}, KLayout~\cite{noauthor_klayoutklayout_2026} and Netgen~\cite{edwards_rtimothyedwardsnetgen_2026} for physical verification, and LibreLane/OpenROAD~\cite{noauthor_librelanelibrelane_2026,noauthor_-openroad-projectopenroad_2026} for physical implementation.
Every new cell, regardless of the step that produced it, traverses the same three-stage pipeline: its transistor netlist is obtained and proven (C1), the agent draws its layout (C2, Sec.~\ref{sec:agent}), and the cell is characterized, compared with what it replaces and published (C3).
The netlist of a pattern-driven cell is derived automatically; that of a function-driven cell is provided by the designer (Sec.~\ref{subsec:functional_path}) and checked against the cell's function on every input vector in ngspice before layout. Apart from this optional netlist proposal, which the designer reviews, the language model produces a single artifact per cell: its layout generator, which is fixed once verified. Every other stage is executed locally by a deterministic tool and is reproducible without a model. A coherence record logs, for every stage, its configuration and a content digest of each file it read and wrote, so re-running an upstream stage marks all dependent results as stale instead of silently producing a chip assembled from inconsistent inputs.

\subsection{Function-Driven Cells}
\label{subsec:functional_path}
\label{subsec:synthesis}

The design is first simulated against a cocotb testbench, which remains the functional reference throughout the flow and is re-run on every later gate-level netlist; Yosys then synthesizes the design, and ABC maps it onto the PDK library.
The function-driven step considers Boolean functions rather than gate structures, and looks for functions that the technology mapper can implement with one new cell, i.e., \emph{mappable} cells. The mapper may build the same function in many different gate configurations: in our posit ALU test design (Sec.~\ref{subsec:chip_results}), the 640 gates that compute a three-input majority are spread over 82 distinct structural patterns, yet collapse into a single NPN class.

\textbf{Ranking.} For every gate, AION enumerates its $k$-feasible cuts ($k \le 4$). A cut is a set of at most $k$ signals (the leaves) that separates the gate from the primary inputs, so the logic between them (the cone) computes a single function of the leaves. AION computes each cut's truth table and groups the cuts into NPN classes, i.e., functions equal up to input permutation, input negation and output negation~\cite{huang_fast_2013}. Canonicalization cost limits $k$: a four-input function has 768 NPN transforms, a five-input one 7{,}680. Each occurrence is weighted by the area of its fanout-free cone, the gates that drive only the root, which is the area a single cell would free. The median freed area per occurrence is the area budget a new cell must meet to be attractive to the mapper.

\textbf{Selection and cell netlist.} The designer manually selects the cells to implement from the ranking. They fall into two categories: (i)~functions with no counterpart in the library, such as an inverting three-input majority gate; and (ii)~functions for which the library already provides a cell that the synthesizer nevertheless builds from other gates, such as a two-input multiplexer (MUX2), showing that the PDK cell is not cost-competitive. For both categories, the designer provides the transistor netlist; the flow does not generate it. The designer may use an LLM outside the flow: for the AION chip, an LLM proposed the netlists of MUX2I, MUX4I and MAJ3I in an interactive session, and the designer reviewed and finalized them. This help matters most when the netlist need not be static complementary CMOS: it may use, for instance, transmission-gate or (buffered) pass-transistor logic~\cite{zhou_buffer_2001}, for which no mechanical derivation exists (as of today). For category~(i), a static CMOS netlist could in principle be derived mechanically, as for the pattern-driven cells (Sec.~\ref{subsec:cell_netlists}), but this is not yet automated; for category~(ii), the goal is a cheaper implementation of the existing function. Either way, the netlist is accepted only after an exhaustive SPICE simulation shows that it matches the target function on every input vector. A provisional Liberty model lets synthesis try a cell before it is drawn.

\textbf{Re-synthesis.} The Liberty models of the published cells are added to the PDK library, so that the mapper sees them, and the design is re-synthesized. ABC is never forced to use the new cells: it selects them only where they reduce the mapping cost. The step is therefore \emph{tool dependent}: its cells must be mappable, and since ABC maps only single-output cells, multi-output cells are left to the pattern-driven step. In future work, we will consider more advanced, closed-source mappers. These can map onto multi-output cells, so the function-driven step can then target multi-output cells as well.

\subsection{Pattern-Driven Cells}
\label{subsec:structural_path}

\textbf{Mining.} The re-synthesized netlist is converted into a graph of cell instances connected by nets and mined for recurring connected subgraphs. Instances of function-driven cells are excluded, since they may use a logic style other than static CMOS. Configurable limits bound the number of cells in each cluster and its boundary inputs and outputs, so that both single- and multi-output merged cells can be obtained. Candidates are ranked by occurrence count or by estimated area saving, which assumes a configurable ratio between the area of a merged cell and that of the cells it replaces (90\% by default).

\textbf{Selection and rewriting.} Every retained pattern must be drawn, so either a top-ranked subset or a hand-curated selection becomes the extension library. A rewriter replaces the occurrences of the selected patterns with the merged cells, kepler-formal proves the rewritten netlist equivalent to the re-synthesized one, and the cocotb testbench is re-run. Because the mapper is bypassed, this step is \emph{tool independent} and can introduce cells that the mapper could never select, such as multi-output cells in the case of ABC.

\subsection{Cell Netlist and Functional Proof (C1)}
\label{subsec:cell_netlists}

Each new cell is verified against a \emph{reference}: a gate-level circuit of PDK cells with the same function. For a pattern-driven cell, the reference is the cluster of cells it replaces. For a function-driven cell, it is the cheapest PDK implementation of the function (e.g., OR2 + AOI22 for MAJ3I), which the designer provides along with the transistor netlist; it is also the baseline in C3. From the reference, AION builds a golden model by composing the Liberty functions of its cells, and a reference transistor netlist by composing their SPICE views. The golden model is checked over all $2^n$ input vectors against the gate-level reference in SystemVerilog and against the reference netlist in ngspice.
For a pattern-driven cell, the reference netlist is correct but large, so a netlist minimizer reduces it. The minimizer partitions the gate-level DAG and costs each part two ways: as one resynthesized complementary CMOS stage, with series stacks of at most four devices, or as the original PDK cells. A dynamic-programming search finds the partition with the fewest transistors. Keeping every gate as its original PDK cell is one of the partitions it considers, so the result is never larger than the reference.
Resynthesized stages use single-finger devices with $W_n = 0.74\,\mu$m and $W_p = 1.48\,\mu$m; parts kept as PDK cells keep their PDK sizes. The minimized netlist is first checked by switch-level simulation. The cell netlist, either the minimized one or the designer's for a function-driven cell, must then agree with both the golden model and the reference netlist on every input vector in a three-way ngspice comparison. Once it passes, it becomes the LVS reference for the layout, which the agent may read but never modify.

\subsection{Characterization, Comparison and Signoff (C3)}
\label{subsec:characterization}
\label{subsec:implementation}

A cell that passes verification in the agent loop enters a deterministic chain with no model in the loop. Magic extracts its parasitics, and the extracted netlist is characterized with ngspice into NLDM Liberty tables at a configurable set of corners; the AION chip uses typical (1.20\,V, 25\,$^\circ$C), slow (1.08\,V, 125\,$^\circ$C) and fast (1.32\,V, $-40$\,$^\circ$C).
Each candidate is compared with a baseline that undergoes the same treatment: the PDK cells it replaces, abutted in a row and joined by Metal2 jumpers, or, for category-(ii) cells, the existing PDK cell, followed by an inverter when the new cell has an inverted output. The comparison of area and worst-arc delay, at the typical corner and the same slew and load, yields \textsc{win} if the cell is both smaller and faster, and \textsc{loss} otherwise. The extracted netlist of a pattern-driven cell is re-proven exhaustively, and the GDS, LEF, Liberty, Verilog, SPICE and CDL views are exported. Winning cells are published automatically; losing cells are rejected or published, as the designer configures.

LibreLane then places and routes the final netlist, treating the new cells like any other standard cell. Signoff comprises Magic and KLayout DRC, an XOR between their GDS streams, Netgen LVS, antenna and IR-drop analysis, static timing analysis in all corners, and a gate-level simulation with back-annotated delays. To attribute any difference to the library alone, the same RTL is also hardened with PDK cells only, with identical constraints, die size, placement density, synthesis strategy and PDK; the comparison tool flags runs that differ in any of these. Since the die is fixed, an area saving shows up as lower utilization, and differences below 0.5\% are reported as ties.

\textbf{Automation and designer control.} The designer has four entry points: choosing the design, the PDK and the goal (minimum total area in this work); selecting the function-driven cells and providing their transistor netlist and gate-level reference; keeping the best-ranked pattern-driven cells or hand-picking them; and, in C3, deciding whether losing cells are kept and at which corners cells are characterized. Everything else, from the PDK-only baseline to drawing, characterization, implementation and signoff, runs end to end without human input.

\section{The Drawing Agent (C2)}
\label{sec:agent}
\label{subsec:llm_layout}

\begin{figure}
    \centering
    \includegraphics[width=0.86\linewidth]{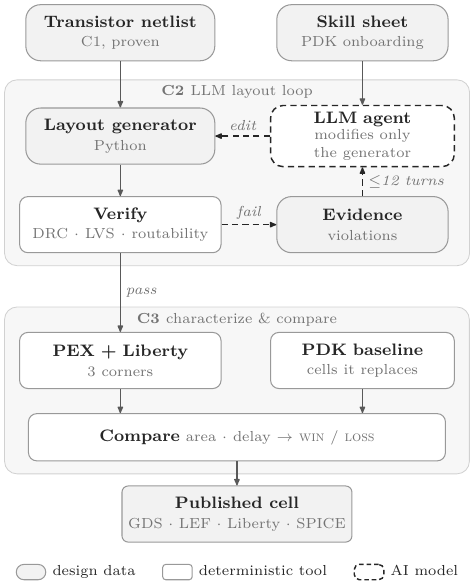}
    \caption{Layout and characterization of one cell. In C2, an LLM agent edits
    only the cell's layout generator. Deterministic tools check each build for
    DRC, LVS, LEF and routability, and any violations go back to the agent as
    evidence. The loop stops on the first clean verdict, after at most 12 turns,
    or when two turns in a row leave the generator unchanged. In C3, which uses
    no model, the cell is extracted, characterized at three corners and compared
    with the PDK cells it replaces. It is then re-proven and published.}
    \label{fig:aion_layout_loop}
\end{figure}

Unlike the other steps of the flow, cell layout is an open-ended search problem. Many arrangements of devices and wires are valid, and finding one that satisfies all design rules while remaining competitive in area and timing requires exploring a large space of floorplans. This is therefore the step entrusted to the AI model (Fig.~\ref{fig:aion_layout_loop}). The agent is an off-the-shelf LLM coding agent; we do not fine-tune any model. What makes it work is how the task is posed to it: the abstraction it writes in, the context it receives, the contract that bounds what it may do, and the loop that drives it.

\subsection{Layout as Code}
\label{subsec:agent_abstraction}

A standard-cell layout is, in GDS, a list of polygons on numbered layers: thousands of coordinates, where one misplaced vertex breaks a design rule or a connection. AION therefore never asks the model for polygons. It poses layout as a Python coding problem, at which LLMs are very capable.
For each cell, the agent writes a Python generator that emits the complete cell geometry, from devices and diffusion to Metal1/Metal2 routing and pins. The generator is written against a custom framework built on the KLayout Python API. The framework encodes what is common to every cell: the SG13G2 cell template (height, rails, site grid, boundary) and primitives that draw cuts with their enclosures, land vias and keep geometry on the 5\,nm grid. The agent decides what is cell-specific: device placement, wells, implants, spacing and routing. Since the primitives always emit valid GDS, a generator takes a few tens of calls instead of hundreds of polygons (Fig.~\ref{fig:layout_as_code}). Unlike template-based generators~\cite{ziesemer_simultaneous_2014, kramer_lclayout_2026}, the framework imposes no layout style beyond the row template, so the agent can also draw complex and non-CMOS gates. Acceptance relies on the PDK's own DRC and LVS decks, so the framework only encodes the rules its primitives need. Switching to another PDK is therefore expected to be lightweight: only the cell template, the technology description, the primitives and the PDK-specific parts of the skill sheet (Sec.~\ref{subsec:agent_context}) change, while the agent, its task prompt and the verification flow are reused unchanged.

\begin{figure}[t]
\begingroup\fontsize{6.6}{7.8}\selectfont
\textit{Raw GDS (what AION never asks for):}
\begin{verbatim}
BOUNDARY LAYER 8 DATATYPE 0
XY 0 0 480 0 480 3780 0 3780
BOUNDARY LAYER 1 DATATYPE 0
XY 145 310 335 310 335 1050
...
(hundreds more)
\end{verbatim}
\textit{Generator written by the agent:}
\begin{verbatim}
c = Cell(name, tech)
c.merge_subcell(draw_well(R(-240,1750,3600,4170),"n",tech))
c.merge_subcell(draw_diffusion(R(150,2075,3080,3195),"p",tech))
c.merge_subcell(draw_poly_gate(R(530,410,660,3375),tech))
c.merge_subcell(draw_via1(Point(850,750),tech))
...
(tens more)
\end{verbatim}
\endgroup
\caption{Layout as code. The same cell as raw GDS polygons and as the generator the agent writes. Cuts, enclosures, via landings and GDS syntax are handled by the primitives, so every generator compiles to valid GDS.}
\label{fig:layout_as_code}
\end{figure}

\subsection{Context: What the Agent Is Given}
\label{subsec:agent_context}

Each session receives four pieces of context, all versioned with the framework:
\begin{itemize}
    \item \textbf{A short task prompt} that states the contract: the single file the agent may create or edit, the target netlist it must never modify, the two commands that verify the cell and explain its failures, and the rule that it must not report success it has not seen verified. The netlist rule is enforced, not trusted: the flow records a SHA-256 hash of the netlist before the first turn and checks it after every turn. If the hash changes, the cell fails and the original netlist is restored, so the layout can only pass LVS against the netlist it was given.
    \item \textbf{A longer skill sheet} that teaches how to draw the cell layout: placing the devices so that each transistor row shares diffusion and the cell fits in whole sites, a known DRC-clean vertical skeleton, routing in Metal1 and when to use Metal2, well taps, pin shapes the chip-level router can reach, and room for the power grid and the neighboring cells. It also documents the verify--evidence loop and the order in which to fix violations. It summarizes the IHP SG13G2~\cite{noauthor_ihp-gmbhihp-open-pdk_2026} design rules that most often fail, and points to the PDK's own rule documentation for the full set. Porting AION to a similar planar process should only require replacing the technology file and the PDK-specific parts of the sheet.
    \item \textbf{One worked example}: the generator of a small, already verified cell.
    \item \textbf{An advisory hook}: after every edit, a static check reports whether the generator builds and flags obvious geometry problems, device-count mismatches and shorts. It is a hint, never a verdict.
\end{itemize}
The agent does not receive the full PDK documentation or raw tool logs upfront, and it receives the full rule tables only on request: in our experiments, such material filled the context of weaker models without helping them (Sec.~\ref{subsec:agent_results}). The agent profile (prompt, skill, hook and standing instructions) is loaded in isolation from any user configuration, so the same agent runs on every machine. The coding agent and the model behind it are both configurable; every cell in this work was drawn by Claude Opus~5.5, running headless in Claude Code: the tape-out cells on 6–16 September 2026, and the cells of Table I on 15–16 November 2026 (Claude Code 2.1.325, high reasoning effort).

\subsection{Contract and Grading}
\label{subsec:agent_contract}

The agent may edit only the generator file. Its tools are restricted to reading and editing files and to running the layout tool's commands; the netlist, the GDS and every report are evidence it may read but not change.
After each agent turn, the generator file on disk is graded by the host, never by the agent itself. The verification step (1)~builds the GDS; (2)~runs DRC with both Magic and KLayout; (3)~runs Netgen LVS against the netlist proven in C1; (4)~checks the LEF abstract, including the cell class, geometry and power pins; (5)~runs pin-access analysis with OpenROAD's detailed router on the cell placed in both normal and flipped rows; and (6)~enforces routability rules extracted from iterative place-and-route runs: room for the via stacks that connect the power grid to the rails, DRC-clean abutment with neighboring cells, and legal placement on the site grid. An accepted cell can therefore be routed without further intervention.
The verdict is a single \texttt{RESULT:} line. The agent can run the same verification itself, and the prompt encourages it to do so early, on an incomplete generator, because a three-minute tool run answers geometric questions faster and better than reasoning does. But only the host's own run counts: neither the agent's exit status nor its summary is read, a session that timed out after writing a correct generator has done its work, and one that exited cleanly without touching the file has not.

\subsection{The Loop}
\label{subsec:agent_loop}

The loop runs the agent in turns. Each turn is a fresh headless session that carries over no conversation history and no memory, so that the context is neither saturated nor polluted by the logs and failed attempts of earlier turns. A turn receives only the generator on disk, the last verdict and an evidence packet that summarizes the DRC and LVS violations and the routability issues: it starts from what the tools measured, not from what the previous session believed. The loop stops at the first clean verdict or when a budget runs out. The budgets, 12 turns of at most 30 minutes each, are not tuned: they only keep the agent from running endlessly, while leaving enough iterations and time for a cell to be drawn. Both are set in the agent profile, together with optional caps on the cost per turn and per cell. The loop also stops early if two consecutive turns leave the generator unchanged, a sign that the agent has stalled rather than that the layout is hard. Since cells are independent, they can be drawn in parallel sessions.

\textbf{Provenance and reuse.} Every session is logged with the agent profile, the model, the session identifier, the number of steps, the cost and the duration, and every published cell carries this provenance. The accepted generator is stored with the cell's artifacts, so all downstream steps can be re-run without the model. Drawn cells are kept in a library shared across designs and keyed by a canonical form of the pattern they implement, so a cell that another design needs again is reused at no model cost.

\section{Results}
\label{sec:results}

We evaluate AION in two separate experiments with different setups. The first is the \emph{tape-out}: the dual-precision posit ALU hardened into a $4\times2$ Tiny Tapeout~\cite{noauthor_tiny_nodate} tile in IHP SG13G2 and sent for fabrication in September 2026\footnote{Project page: \url{https://www.tinytapeout.com/chips/ttihp26b/}.}, with 3 function-driven and 25 pattern-driven cells, characterized and signed off in all three corners (Sec.~\ref{subsec:chip_results}). The second is a \emph{multi-design study}, in which we compare the posit ALU, the CVE2 32-bit RISC\nobreakdash-V core~\cite{cve2}, and a SHA-256 core~\cite{sha}, each hardened with 2 function-driven and 10 pattern-driven cells (Sec.~\ref{subsec:other_designs}). Before turning to the designs, we report how the drawing agent itself performed (Sec.~\ref{subsec:agent_results}).

\subsection{The Agent at Work}
\label{subsec:agent_results}

\textbf{Time, tokens and cost.} Table~\ref{tab:agent} summarizes the drawing sessions of the 16 cells that were drawn from scratch in the SHA-256 and RISC-V runs of the multi-design study (the other cells of these runs were reused from the shared library at no model cost). The 28 cells of the tape-out (Sec.~\ref{subsec:chip_results}) were drawn by the same loop and model in September 2026, before the flow saved its session logs; their verdicts are on record, but not their time, tokens or cost, so they are not in the table. Every cell reached a clean DRC, LVS and routability verdict in the first turn of the loop. A session took a median of 5.7 minutes and 32k output tokens, and cost US\$1.31 at list API prices. Within its session, the agent typically ran the verification tools itself (with a median of 1 per session) on intermediate versions of its generator.

\begin{table}[t]
    \centering
    \caption{Drawing sessions of Claude Opus~5.5 for the 16 cells drawn from scratch in the SHA-256 and RISC-V runs of the multi-design study. Cost at list API prices of November 2026, as reported by Claude Code.}
    \label{tab:agent}
    \begin{tabular}{lrrr}
        \toprule
        Per cell & Median & Mean & Range \\
        \midrule
        Loop turns to a clean verdict & 1     & 1     & 1--1 \\
        Verification runs by the agent & 1 & 1.6 & 1-3 \\
        Agent wall time (min)         & 5.7   & 6.0   & 2.6--11.7 \\
        Output tokens (k)             & 32    & 34    & 13--61 \\
        Cost (US\$)                   & 1.31  & 1.39  & 0.78--2.65 \\
        \bottomrule
    \end{tabular}
\end{table}

\textbf{Quality of the delivered layouts.} Passing verification makes a cell correct and routable, but not necessarily better than what it replaces: the loop stops at the first clean layout and never asks the agent to improve it. We therefore compared each of the 16 cells of Table~\ref{tab:agent} with the abutted PDK cells it replaces. Six are both smaller and faster (\textsc{win}); the other ten are better in one metric only: six save one site (9--12.5\% of the area) for 0--2.4\% more delay, two keep the same area and are faster, and two are 11--28\% faster at the cost of two to four sites. Since the gain usually outweighs the loss, all cells were kept.

\textbf{Open-weight models.} We also evaluated three open-weight models, moonshotai/Kimi-K2.7-Code, Qwen/Qwen3.5-397B-A17B and openai/gpt-oss-120b, with context windows of 262k, 128k and 128k tokens as configured in our harness, in August–September 2026. They were served through an institutional OpenAI-compatible endpoint, so no API price applies, and driven by a separate harness built on the GitHub Copilot CLI, which receives a host-computed evidence packet at each iteration. None of them produced a DRC- and LVS-clean cell. The models rarely wrote wrong code: asked for a whole cell, they spent their completion budget on reasoning and emitted no code, while a narrow edit, such as placing four poly gates at given positions, was answered correctly. Possible reasons for this behavior are discussed in Sec.~\ref{sec:lessons}. Preliminary tests with GLM 5.3 Flash, with a 750k-token context, are more encouraging.

\subsection{The Taped-Out Chip}
\label{subsec:chip_results}

\begin{figure}[t]
    \centering
    \begin{subfigure}{\linewidth}
        \centering
        \includegraphics[width=\linewidth]{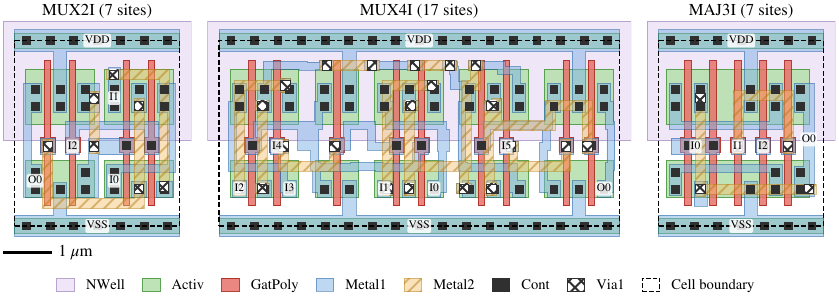}
        \caption{Function-driven cells: MUX2I, MUX4I and MAJ3I}
        \label{fig:aion_cells_function}
    \end{subfigure}

    \vspace{0.5em}

    \begin{subfigure}{\linewidth}
        \centering
        \includegraphics[width=\linewidth]{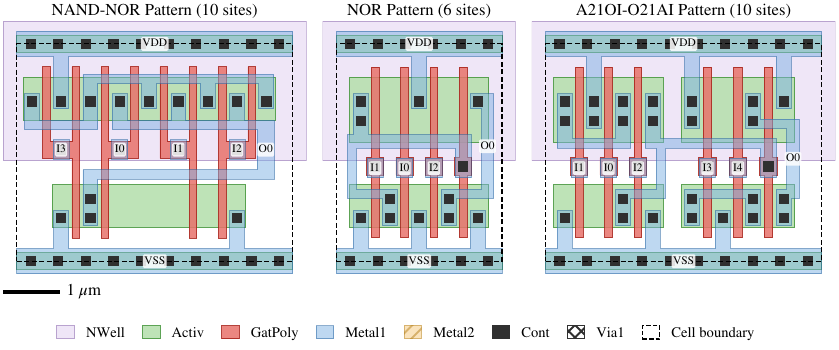}
        \caption{A selection of pattern-driven cells}
        \label{fig:aion_cells_pattern}
    \end{subfigure}
    \caption{Extension cells as drawn by the layout agent: (a)~the three
    function-driven cells and (b)~a selection of pattern-driven cells.}
    \label{fig:aion_cells}
\end{figure}

\textbf{Extension cells.} The function-driven step added three cells: MUX2I, MUX4I and MAJ3I. They occupy 7, 17 and 7 placement sites, against 13, 24 and 11 sites for the PDK cells they replace (a PDK multiplexer plus an inverter, and an OR2 + AOI22 for the inverted majority). The pattern-driven step mined 157 candidate patterns, of which the 25 most frequent were selected and substituted at 438 locations. Fig.~\ref{fig:aion_cells} shows the three function-driven cells and a selection of pattern-driven cells as drawn by the agent. The layout quality varies between cells. Some, such as the NOR pattern, are compact: diffusion is shared, and there is no dummy polysilicon and no redundant contact. Others, such as MUX4I, still beat the PDK implementation but are far from optimal, with unnecessary zig-zag wires and misalignments. The cause of this variation is not yet understood. Future work could add a layout evaluator that detects such inefficiencies and asks the drawing agent to fix them.

\begin{figure}[t]
    \centering
    \begin{subfigure}{\linewidth}
        \centering
        \includegraphics[width=\linewidth]{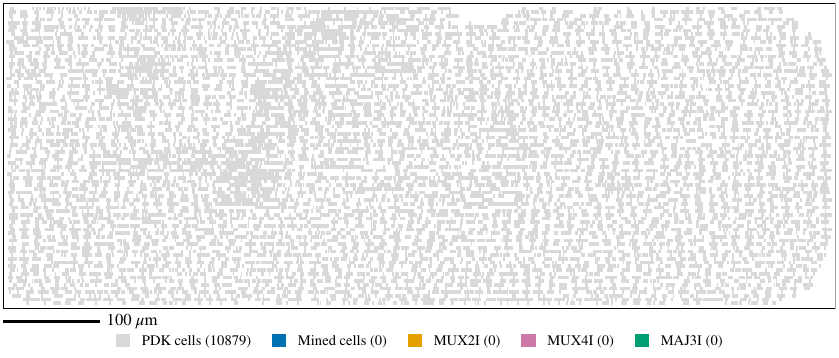}
        \caption{PDK-only baseline}
        \label{fig:placement_baseline}
    \end{subfigure}

    \vspace{0.5em}

    \begin{subfigure}{\linewidth}
        \centering
        \includegraphics[width=\linewidth]{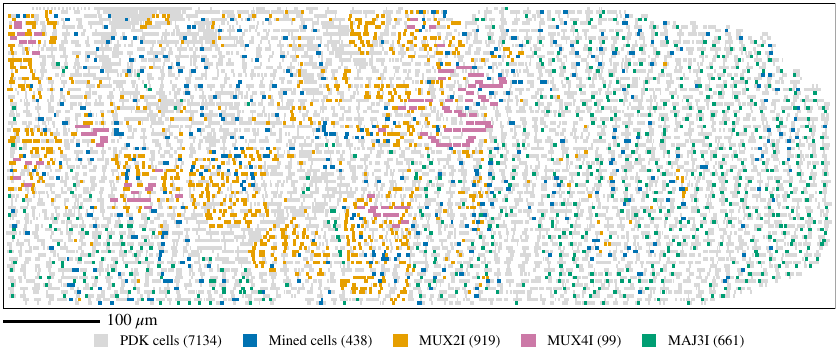}
        \caption{AION, with function-driven and pattern-driven cells
        highlighted}
        \label{fig:placement_aion}
    \end{subfigure}
    \caption{Placement of the hardened tile for (a)~the PDK-only baseline and
    (b)~the AION run, which contains 2{,}117 extension-cell instances. Both
    runs use the same die and placement density target.}
    \label{fig:aion_placement}
\end{figure}

\textbf{Post-route results.} During re-synthesis, ABC instantiated MUX2I, MUX4I and MAJ3I 919, 99 and 661 times, and the netlist rewritten by the pattern-driven step was proven equivalent and passed the full cocotb testbench. Table~\ref{tab:results} compares the chip hardened with AION against the PDK-only baseline. Both runs are signoff-clean, with zero DRC, LVS, XOR, antenna, slew, capacitance, setup and hold violations in all three corners. The 2{,}117 extension-cell instances account for 26.9\% of the standard-cell area (Fig.~\ref{fig:aion_placement}). Standard-cell area decreases by 8.37\%, which, on the fixed die, appears as a drop in core utilization from 46.85\% to 42.93\%, and routed wirelength decreases by 11.50\%. Inverter area increases by 479\,$\mu$m$^2$, likely because the non-inverted polarity of an extension cell's output is sometimes required, but this is far outweighed by the 9{,}771\,$\mu$m$^2$ reduction in multi-input combinational area. Of the 8.37\% reduction in standard-cell area, about 7.1 percentage points are attributable to the function-driven cells, 0.5 to the pattern-driven cells, which were limited to two-cell clusters of simple AOI/OAI and NAND/NOR gates, and 0.7 to fewer timing-repair buffers.
Static timing analysis and power estimation also indicate improved setup slack and lower total power, but we refrain from quantifying these gains until the characterization of the new cells has been validated; area, utilization and wirelength are measured directly on the layout. As a cross-check, we characterized the PDK's INV, NAND2 and MUX2 cells from their extracted layouts with our chain: in all three corners, their median delays differ from the PDK Liberty by -3.6\% to +5.4\%. New cells and their baselines go through the same chain, so their comparison is like for like; power and the transmission-gate cells are not yet validated. All results stem from a single seeded run; silicon measurements will follow fabrication.

\begin{table}[t]
    \centering
    \caption{Hardened AION chip versus the PDK-only baseline after placement,
    routing and signoff, both hardened under identical constraints ($\Delta$ is the relative change with respect to the baseline).}
    \label{tab:results}
    \begin{tabular}{lrrr}
        \toprule
        Metric & Baseline & AION & $\Delta$ \\
        \midrule
        Std-cell area ($\mu$m$^2$)     & 121{,}741 & 111{,}546 & $-8.37\%$ \\
        Core utilization (\%)          & 46.85      & 42.93      & $-8.37\%$ \\
        Placed instances (excl.\ fill) & 10{,}879  & 9{,}251   & $-14.96\%$ \\
        Routed wirelength (mm)         & 406.637     & 359.885     & $-11.50\%$ \\
        Signoff violations             & 0         & 0         & -- \\
        \bottomrule
    \end{tabular}
\end{table}

\subsection{Multi-Design Study}
\label{subsec:other_designs}

To see whether the gains carry over, we ran the flow on CVE2~\cite{cve2}, a 32-bit RISC-V core, on the secworks SHA-256 core~\cite{sha}, and on the posit ALU, each limited to two function-driven cells (MAJ3I and MUX2I) and its ten top-ranked pattern-driven cells. Each design keeps its own clock and die, and all runs use the typical corner only. All AION runs are signoff-clean, pass equivalence checking and pass post-route gate-level simulation. Standard-cell area decreases by 4.64--7.43\% and routed wirelength by 5.25--11.49\% (Table~\ref{tab:designs}). The function-driven cells give most of the gain on the posit ALU, which is rich in multiplexing and majority logic, and on SHA-256. On CVE2, the pattern-driven step contributes more, mostly by reducing hold fixing. Many CVE2 registers hold their value by feeding their output back to their input through two gates. Merging these two gates into one cell makes this short path slightly slower, so about 390 fewer register inputs need hold buffers to meet the 0.1\,ns hold margin. This is not placement noise: over five placements of each netlist, every AION run used fewer hold buffers (1{,}592--1{,}610) than every run without pattern-driven cells (2{,}009--2{,}041). Because the cell library can be shared across designs, a cell drawn for one design can be reused by the others at no model cost, and several cells of the final CVE2, SHA-256, and posit ALU runs were taken from the library instead of being drawn again.

\begin{table}[t]
    \centering
    \caption{Post-route results with a common cell set (2 function-driven + 10 pattern-driven cells) against each design's PDK-only baseline, typical corner. The split gives the share of the area reduction from each step, in percentage points.}
    \label{tab:designs}
    \begingroup\ifmarkup\fi
    \begin{tabular}{lrrr}
        \toprule
        & Posit ALU & CVE2 & SHA-256 \\
        \midrule
        Std-cell area $\Delta$         & $-7.43\%$ & $-4.64\%$ & $-4.68\%$ \\
        \quad function / pattern (pp)  & 7.0 / 0.4 & 1.7 / 3.0 & 2.7 / 2.0 \\ \midrule
        Routed wirelength $\Delta$     & $-11.49\%$ & $-5.25\%$ & $-9.93\%$ \\
        \bottomrule
    \end{tabular}
    \endgroup
\end{table}

\section{Takeaways for Agentic Physical Design}
\label{sec:lessons}

We summarize our experience in four takeaways, which we expect to hold for other physical-design tasks where an agent produces an artifact that tools can check.

\textbf{T1: Never trust the agent alone; grade the artifact.} DRC and LVS play for layout the role that a compiler and a test suite play for code: one checks that the drawing can be manufactured, the other that it is exactly the intended circuit, without judging whether the circuit is a good one. An agent's statement that ``DRC and LVS are clean'' is not evidence. In our early experiments, Kimi-K2.7-Code, run outside the loop, reported success for a generator that was still the untouched scaffold. 
AION therefore reads neither the agent's exit status nor its summary, grades only the file on disk, and, if the cell does not pass, passes the tools' verdict back as the next turn's input. The same rule made the loop robust to failures that have nothing to do with the model: sessions cut off by a usage limit, or returning without doing anything, were simply graded as unchanged generators. An agent left to judge its own work may claim a success it has not reached; in a loop where only the tools' verdict counts, its claims are irrelevant, and the tools' evidence steers it until the cell actually passes.

\textbf{T2: Pose the task with the right abstraction.} The abstraction decides what the model has to get right. At the level of GDS, a layout is a long list of polygons, where one wrong coordinate breaks the cell; at the level of a Python generator built from correct-by-construction primitives, it is a short program that the framework always renders into valid polygons. Raising the abstraction moves cuts, enclosures, via landings and the cell template into code, removes the most error-prone details from the agent's responsibility, and leaves its reasoning for floorplanning and routing, the part of the problem that actually requires search. The skill sheet completes the abstraction, like a PDK onboarding document for a new colleague: it gives a method and the rules that matter, not a sequence of edits.

\textbf{T3: The context decides, and it must be tailored to each model.} With the same task, Claude Opus~5.5 reached a clean cell in the first turn for every cell of Table~\ref{tab:agent}, while the smaller-context open-weight models we tried did not reach one. We do not read this as a limit of those models: their harness was built separately and never tuned as far as the one used with Claude, and their failures point to the context rather than to the model. They did not write wrong layouts; they never finished reasoning. A local edit that the evidence names was answered in seconds, while a goal that requires a global search over the floorplan was not answered at any budget we tried: what a model is asked, and how much of the problem it must hold at once, seems to matter more than the budget it is given. More context is not better context. PDK files, rule decks and raw DRC reports filled the window without helping, in a generic agent CLI the scaffolding alone can outweigh the task, and the window itself differs, 1M tokens for Claude against 256k for Kimi-K2.7-Code. Claude, given the whole cell, a short contract and a method, explored on its own; another model may need the same method split into narrower steps and a skill written for it. Models also fail differently: in our experience, Kimi overthinks, Qwen plateaus and forgets what it already tried, and Claude explores. Changing the model therefore means re-tailoring the context and the skill, not the flow.

\textbf{T4: Keep deterministic what is already solved; use the model only where the problem is open-ended.} Finding candidate cells, proving them, characterizing them, placing, routing and signing off are served by tools that are deterministic and exact: the same input always yields the same result, which can be checked and re-run at no cost. Replacing any of them with a model would trade an exact answer for a non-deterministic one, which would then have to be checked by the very tool it replaced. AION therefore delegates none of these steps to the model. The agent receives only the open-ended problem that has no good deterministic solution in an open flow, drawing a compact layout under an arbitrary rule deck, and the designer keeps the decisions that encode intent: the goal, the cells to build and whether a losing cell is kept (Sec.~\ref{subsec:characterization}). The model's output is a short, readable generator that the designer can inspect, rather than a stream of decisions spread over the flow.

\section{Conclusion}
\label{sec:conclusion}

We presented AION, an open-source RTL-to-GDS flow in which an LLM agent extends a foundry standard-cell library with cells derived from the target design, and the flow carries them through to a signed-off tape-out. The cells are selected from the design in two consecutive steps: a function-driven step based on NPN ranking and a pattern-driven step based on netlist mining.  Every new cell is exhaustively verified against its reference, drawn by an LLM agent inside a loop gated by DRC, LVS, and routability checks, characterized and compared against the PDK cells it replaces. Throughout, the flow follows a single principle: \textit{the model draws, the tools decide}.

Posed at the right abstraction, as a Python generator on correct-by-construction primitives, and given a narrow contract and a method rather than step-by-step instructions, layout drawing was within reach of a frontier model: Claude Opus~5.5 drew each of the 16 cells of the SHA-256 and RISC-V runs in a single loop turn, for a median of 5.7 minutes and US\$1.31 per cell. The open-weight models we tried did not reach a clean cell, which points to a context not yet tailored to them rather than to a limit of the models (Sec.~\ref{sec:lessons}). Applied to a dual-precision posit ALU on a Tiny Tapeout tile in IHP SG13G2, AION reduced standard-cell area by 8.37\% and routed wirelength by 11.50\% with respect to a PDK-only baseline, with a fully clean signoff; on a RISC-V core and a SHA-256 core, standard-cell area decreased by 4.64\% and 4.68\%, and routed wirelength by 5.25\% and 9.93\%. The balance between the two steps depends on the design, which is why AION keeps both.

When the model draws and open tools decide, custom cells no longer require an expert layout team or commercial licenses. With an open PDK, open tools and an open flow, every step from RTL to GDS can be re-run and checked by anyone, and each design can get the cells it needs instead of fitting a fixed, generic library.

Future work follows two directions. On the AI side, we aim to reach the same results with smaller, cheaper models that can run locally, by tailoring the context, tools and loop to each model (we have started testing GLM 5.3 Flash, which has a 750k-token context), to make the agent optimize a layout beyond the first one that passes, and to extend the flow to commercial EDA tools. On the cell side, we will measure the fabricated chip and validate the timing and power characterization, explore drive strengths and the number of inputs and outputs, extract faster cells from the critical path instead of the most frequent ones, and port the flow to other PDKs and larger designs.

\section*{Acknowledgment}
This work was supported in part by the Swiss State Secretariat for Education, Research, and Innovation (SERI) through the SwissChips research project.
 
\section*{Artifact Availability}
All artifacts are open source. The design flow, the agent profiles (prompts, skill sheet and hooks) and the standard-cell tools are available at \url{https://github.com/esl-epfl/aion_framework}.

\bibliographystyle{IEEEtran}
\bibliography{IEEEabrv,IEEEReferences}
\end{document}